\documentclass[conference]{IEEEtran}
\IEEEoverridecommandlockouts
\usepackage{newtxtext}
\usepackage{cite}
\usepackage[hyphens]{url}
\usepackage{amsmath,amssymb}
\usepackage{graphicx}
\usepackage{textcomp}
\usepackage[table]{xcolor}
\usepackage{paralist}
\usepackage{booktabs}
\usepackage{tabularx}
\usepackage{enumitem}
\setlist{leftmargin=*}

\newcommand{\tablebodyfont}{\scriptsize}

\newif\ifoptionalfloats
\optionalfloatsfalse

\newcommand{\SlowUS}{\ensuremath{1.60\times}}

\newcommand{\SlowGThree}{\ensuremath{4.77\times}}
\newcommand{\SlowGThreeTuned}{\ensuremath{1.68\times}}
\newcommand{\SlowGThreeOneWayTuned}{\ensuremath{1.25\times}}

\newcommand{\SlowGSeventeenPlaced}{\ensuremath{3.93\times}}
\newcommand{\SlowGSeventeenNaive}{\ensuremath{8.75\times}}
\newcommand{\SlowTwoGlobal}{\ensuremath{4.84\times}}

\newcommand{\tauUS}{0.155\,s}
\newcommand{\WANshareSame}{7\%}
\newcommand{\WANshareUS}{38\%}
\newcommand{\WANshareGlobal}{79\%}
\newcommand{\PlacementGainUS}{\ensuremath{1.35\times}}

\newcommand{\PlacementGainMax}{\ensuremath{1.75\times}}
\newcommand{\PlacementGainSeventeen}{\ensuremath{2.06\times}}

\newcommand{\TransportGain}{\ensuremath{2.84\times}}
\newcommand{\EgressThreeDC}{\$3.7M}
\newcommand{\EgressThreePct}{28\%}

\newcommand{\EgressSevenPct}{85\%}
\newcommand{\EgressSeventeenDC}{\$29.4M}
\newcommand{\EgressSeventeenPct}{226\%}
\newcommand{\EgressPerCut}{\$1.8M}
\newcommand{\BESameMixed}{10\%}
\newcommand{\BESameMixedEg}{50\%}

\newcommand{\BEUSAllEg}{55\%}
\newcommand{\BEUSMixedEg}{84\%}
\newcommand{\BEGlobalAll}{85\%}
\newcommand{\BEGlobalAllOptimistic}{42\%}
\newcommand{\FailPess}{\ensuremath{3.71\times}}
\newcommand{\PtwoPCorner}{\ensuremath{8.80\times}}

\newcommand{\SlowSameRange}{\ensuremath{1.00\text{--}1.07\times}}
\newcommand{\SlowUSOpt}{\ensuremath{1.01\times}}

\newcommand{\SlowUSRange}{\ensuremath{1.01\text{--}1.60\times}}

\newcommand{\BEUSAllEgRange}{29\%--55\%}
\newcommand{\BEUSMixedEgRange}{44\%--84\%}
\newcommand{\BEUSAllNoEgRange}{1\%--38\%}
\newcommand{\BEUSMixedNoEgRange}{2\%--57\%}
\newcommand{\SlowGThreeOpt}{\ensuremath{1.23\times}}
\newcommand{\SlowGThreeOptFifty}{\ensuremath{1.77\times}}
\newcommand{\SlowGThreeRange}{\ensuremath{1.23\text{--}4.77\times}}

\newcommand{\BEGThreeAllEgRange}{42\%--85\%}
\newcommand{\BEGThreeMixedEgRange}{63\%--never}
\newcommand{\BEGThreeAllNoEgRange}{19\%--79\%}
\newcommand{\BEGThreeMixedNoEgRange}{28\%--never}
\newcommand{\SlowGSevenOpt}{\ensuremath{1.15\times}}

\newcommand{\BEGSevenAllEgRange}{87\%--96\%}
\newcommand{\BEGSevenMixedEgRange}{never}
\newcommand{\BEGSevenAllNoEgRange}{13\%--74\%}
\newcommand{\BEGSevenMixedNoEgRange}{15\%--86\%}

\newcommand{\BEGSeventeenAllEgRange}{never}
\newcommand{\BEGSeventeenMixedEgRange}{never}
\newcommand{\BEGSeventeenAllNoEgRange}{15\%--75\%}
\newcommand{\BEGSeventeenMixedNoEgRange}{17\%--82\%}
\newcommand{\BESameAllEgRange}{28\%--33\%}
\newcommand{\BESameMixedEgRange}{43\%--50\%}
\newcommand{\BESameAllNoEgRange}{0\%--7\%}
\newcommand{\BESameMixedNoEgRange}{0\%--10\%}
\newcommand{\tauGThree}{0.967\,s}

\newcommand{\StageTime}{0.21\,s}
\newcommand{\FailPessWallClock}{\ensuremath{1.24\times}}
\newcommand{\PtwoPCornerWallClock}{\ensuremath{2.95\times}}
\newcommand{\FailPessOpt}{\ensuremath{1.71\times}}
\newcommand{\PtwoPCornerOpt}{\ensuremath{4.06\times}}

\begin{document}

\title{The Cost of Going Wide: LLM Training across Geo-Distributed GPU Networks}

\author{\IEEEauthorblockN{Rabimba Karanjai, Yang Lu, Jianyi Yang, Lei Xu, Weidong Shi}}

\maketitle

\begin{abstract}
Training across geo-distributed GPU sites is advocated as an alternative to a single hyperscale data center, and real capital and research now rest on its viability. We quantify that viability for synchronous 3D-parallel training. We extend the profile-driven vTrain model to pipeline stages split across data centers connected by TCP over wide-area links, apply it to Megatron-Turing NLG 530B, and report each result as a range from untuned TCP to tuned transport. Three results hold across the whole range. Egress grows with every pipeline cut, for every parallelization plan: at multi-provider prices it adds \EgressThreePct{} of the single-site budget with three sites and \EgressSeventeenPct{} with seventeen, so seventeen multi-provider sites never break even and seven need at least \EgressSevenPct{}. Pipeline ordering matters, and greedy ordering is not enough at scale. In emulation, faster accelerators raise the relative penalty of cross-region training. The time penalty itself depends on transport: three sites slow training by \SlowSameRange{} within a region, \SlowUSRange{} across the U.S., and \SlowGThreeRange{} across three continents. With untuned TCP each cross-region transfer rivals or exceeds a pipeline stage's compute, so the slowest hop paces the pipeline, and break-even needs node-price discounts of \BEUSAllEg{} across the U.S.\ and \BEGlobalAll{} for three global sites. With tuned transport and ample inter-site bandwidth the slowdown shrinks and egress becomes the binding cost: those three sites still need a \BEGlobalAllOptimistic{} discount. A reliability sensitivity shows permissionless peer-to-peer settings fare worse still. 
vTrainNet is a tool supporting recompute of this frontier as networks and prices change.
\end{abstract}

\section{Introduction}

Large Language Models (LLMs) are transformer-based models whose capability scales with parameter count, which now ranges from hundreds of millions in early models to hundreds of billions (e.g., GPT-3 at 175B) and trillions in the most recent ones.

The cost of training a Large Language Model (LLM) is a significant hurdle in AI development, primarily driven by the immense computational resources required for this task. 
This typically involves vast arrays of high-end GPUs or specialized AI accelerators that run for weeks or even months. While early models like the original Transformer cost hundreds of dollars to train, for recent frontier LLMs, public estimates of training cost are uncertain and methodology-dependent. Recent analyses suggest that the cost of final training runs has grown rapidly, with accelerator hardware, energy, and staff dominating total development cost. Under cloud-rental assumptions, some estimates place Gemini Ultra's training cost near \$192M. GPT-4-class systems are generally estimated in the tens to hundreds of millions, depending on whether the accounting includes only the final run or broader development effort~\cite{cottier2024rising,visualcapitalistChartedSurging}. 

These escalating expenses mean that training cutting-edge LLMs from scratch is generally only feasible for large, well-funded organizations, pushing many others to utilize and fine-tune existing pre-trained models as a more cost-effective alternative. The highly centralized LLM training raises two issues:
\begin{inparaenum}[(i)]
    \item It limits the participation of LLM research. Even within the LLM research community, a smaller number of researchers can investigate topics associated with LLM construction because they cannot verify their ideas;
    \item It enlarges the digital divide. Only a few countries can afford to build their own LLMs, which further worsens the already serious digital divide.
\end{inparaenum}

Besides efficient training algorithms and compact models, another option is to make GPUs accessible to a broader audience. Today, most users reach high-end GPUs through centralized cloud services. 
Another potential approach is to utilize decentralized GPU resources for LLM training, where GPUs are hosted by different participants, allowing an end user to request GPUs from multiple sources.
While some systems attempt to offer GPU as a service in a decentralized manner, such as the Akash network~\cite{akashnetwork}, there is a lack of systematic studies on the performance and cost of these environments, especially in the context of LLM training.

Nevertheless, distributed LLM training using a network of GPUs beyond the level of a single service provider or a single data center location has been advocated as an alternative to address some of the issues associated with centralized LLM training. Despite intensive research on distributed LLM training over GPU clusters within a single data center or data centers in close proximity, a knowledge gap persists in training across geo-distributed data centers or decentralized GPU networks.

Advocates of Web3 and AI decentralization have been promoting the concept of AI training over decentralized GPU resources for a range of potential benefits: lower cost, better resilience against single points of failure, reduced trust in a single provider, democratization of AI infrastructure, or simply an alternative to centralized training. In such a case, LLM training must be conducted over wide-area networks with the support of data center to data center communication (DC-to-DC). Although DC-to-DC communication performance has increased significantly in recent years, particularly for geo-distributed data centers owned by large service providers such as Google, AWS, and Azure, the exact impact of WAN on distributed LLM training remains unclear. Open research questions remain regarding both the feasibility and economic viability of this approach compared to distributed training within a single data center, as well as its performance efficiency. 

To answer these questions, we extended vTrain~\cite{bang2024vtrain}, a scalable framework for modeling distributed GPU training performance. We scope our analysis to synchronous 3D-parallel training, the scheme used for frontier dense pretraining, in which pipeline activations cross the wide-area link every micro-batch.
We report every result at two ends of a transport range, untuned TCP (32\,MB window) and tuned transport (512\,MB window, one-way payload and delay). Section~\ref{sec:vtrainnet} defines both. Our extension systematically evaluates LLM training over geographically distributed data centers and explores the influence of factors such as network latency, parallelization, and GPU rental price on training performance and efficiency. We selected vTrain because its predictions are built from CUDA kernel traces profiled on the target GPU, which makes them accurate and flexible, and because it has been validated against the reported training performance of Megatron-Turing NLG 530B. 

The main contributions of the work are the following: 
\begin{itemize}
\item \textbf{vTrainNet.} A profile-driven model of synchronous 3D-parallel training across data centers, extending vTrain with a TCP wide-area transfer model and egress/ingress accounting.
\item \textbf{A feasibility frontier reported as a range.} Slowdown and break-even GPU-price discount across distance, number of sites, parallelization plan, transport tuning, shared inter-site bandwidth, egress price and fleet composition (Section~\ref{sec:cost}).
\item \textbf{Results that hold across the range.} Egress sets a floor on the break-even discount (\EgressThreePct{} of the budget for three sites, \EgressSeventeenPct{} for seventeen). The bottleneck-optimal pipeline ordering beats random orderings at both ends (for seventeen sites by 1.34$\times$ with tuned transport and \PlacementGainSeventeen{} with untuned TCP) and greedy ordering fails at seventeen sites; and, in emulation, faster compute raises the relative penalty of cross-region training.
\item \textbf{When the wide-area hop paces the pipeline.} With untuned TCP the per-micro-batch wide-area delay (\tauGThree{} across three continents) exceeds a stage's compute (\StageTime{}). The slowest hop then sets the added time, and the extra GPU cost depends on GPUs per pipeline replica, not on data parallelism. With tuned transport, transfers overlap compute and the penalty falls to \SlowGThreeOpt{}.
\item \textbf{A reliability sensitivity} for permissionless peer-to-peer settings (Section~\ref{sec:p2p-overlay}).
\end{itemize}

\section{Motivation and Problem Statement}\label{sec-problem-statement}

The pursuit of more capable models, governed by empirical scaling laws, has created a demand for high-end GPUs that outstrips supply. Combined with the physical and economic constraints of single-site hyperscale data centers, this scarcity motivates more distributed training paradigms. Two distinct models have emerged: decentralized, permissionless GPU-sharing marketplaces, and geo-distributed, permissioned enterprise training. This section reviews the motivation behind each and states our research questions.

\subsection{Decentralized GPU Network for Training LLMs}

Decentralized GPU networks are a market-driven response to GPU scarcity and to the high costs imposed by a few major infrastructure providers. Platforms such as Akash~\cite{akashnetwork}, Runpod~\cite{runpod}, and Vast.ai~\cite{vast} aim to democratize access to high-performance computing. They create a global secondary market by aggregating underutilized GPU capacity from a geographically scattered pool of providers, including independent data centers, cryptocurrency mining operations, and individuals, and they often claim to be more flexible and cost-effective than centralized clouds~\cite{coindeskCryptosInfrastructure}. Advertised discounts relative to hyperscale on-demand instances depend on GPU type, region, utilization, and availability, so we treat the discount as a sensitivity variable rather than a guaranteed property of these markets.

These platforms are also driven by censorship resistance and user sovereignty. In a permissionless, peer-to-peer environment, developers can operate without the risk of de-platforming by a central authority. Trust rests on crypto-economic incentives rather than an intermediary, and native tokens reward the providers who rent out their GPUs.

The economic incentive for users lies in large price variations across locations: a snapshot of median hourly prices for a single A100 GPU ranges from \$0.28 to \$1.30 across 27 locations~\cite{silicondata}, suggesting savings from sourcing compute in a global marketplace rather than a few high-cost regions.

\subsection{Training over Geo-distributed Data Centers}

In parallel, hyperscalers and large technology companies such as Meta, NVIDIA, and Microsoft are developing systems that train a single LLM across their own geographically distributed data centers. Their motivation is not cost reduction but overcoming the physical scaling limits of a single site, which requires coping with the high-latency, low-bandwidth Wide-Area Networks (WANs) that connect these sites.

Recent research therefore focuses on mitigating the WAN penalty. A system from Microsoft Research India~\cite{palak2024improvingtrainingtimegpu} accelerates multi-data-center LLM training and repurposes network-induced GPU idle time for other training tasks. It builds on active research into communication and scheduling across distributed sites~\cite{yuan2022decentralized,10.1145/3642970.3655843}, such as Meta's MAST~\cite{choudhury2024mast}, which places thousands of training jobs across worldwide data centers to balance load and co-locate compute with data. The goal of this paradigm is to keep scaling the largest models under centralized control in a high-trust, corporate environment.

\subsection{Research Questions}

Both paradigms raise questions that go beyond demonstrations of viability, toward a rigorous understanding of the performance, economics, and architectural limits of these systems.

We ask: (i) how to assess end-to-end training time and cost in a geo-distributed environment, which requires a vTrain-like model that captures wide-area DC-to-DC network behavior under realistic parallelization; (ii) whether decentralized LLM training is economically viable when all factors are counted, comparing total cost with a centralized baseline and including GPU rental price, the opportunity cost of a longer time-to-train, and data egress; and (iii) how WAN bandwidth and latency interact with pricing to determine cost-efficiency. Platform fees, which we do not model, act as a negative discount. Together, the answers mark the practical and economic boundaries of decentralized and geo-distributed LLM training.

Is the answer simply obvious, since wide-area links are slower than the InfiniBand fabric inside a data center? The intuition is obvious in \emph{direction} but not in \emph{magnitude}, and magnitude is what a practitioner acts on: whether the penalty is $1.1\times$ or $5\times$, and what GPU-price discount, if any, offsets it, lead to very different build-versus-rent decisions. Nor is the question settled. Substantial systems work and real capital are committed to making geo-distributed and decentralized training competitive. We address it with a profile-driven performance model rather than assertion, turning folklore into a reproducible result and a tool to recompute it as conditions change. This paper is a feasibility and economic characterization, not a new training approach, and its results identify where optimization effort should be spent.

\section{Training with Geo-Distributed GPU Infrastructure}

Successfully training LLMs across a geographically distributed or decentralized collection of GPUs requires a comprehensive understanding of the underlying communication fabric. The performance of such a system is not solely dictated by the raw GPU computational power but by the complex interplay between the communication patterns of the training workload and the hierarchical nature of the network interconnects. An optimal strategy must intelligently map the different parallelism techniques (tensor, data, and pipeline parallelism) to the appropriate network tier to mitigate bottlenecks.

\subsection{Intra and Inter Node Communication}

The training time of LLMs over a GPU cluster depends on both intra- and inter-node communication support.  NVLink~\cite{NVIDIANVLinkNVSwitch} is designed for fast communication within a single multi-GPU node, particularly for high-performance GPU-to-GPU and GPU-to-CPU data transfers.  It primarily supports intra-node communication and accelerates the training of AI models.  In A100-generation systems, NVLink/NVSwitch provides up to 600 GB/s of GPU-to-GPU bandwidth per GPU, while newer H100-generation systems increase this further. Because our evaluation follows the MT-NLG/vTrain A100 configuration, we parameterize intra-node communication using A100-class NVLink assumptions.  In multi-GPU systems, NVLink establishes a mesh or ring topology to connect GPUs directly, thereby reducing the bottlenecks associated with CPU-mediated communication.

For large-scale cluster networking, InfiniBand (IB)~\cite{infiniband2004infinibandtm,10.1007/978-3-031-07312-0_2} provides high-throughput, low-latency communication across multiple nodes in a data center. 
IB has a dedicated end-to-end network, with each IB switch having a latency of approximately 150--200\,ns, which is significantly lower than traditional Ethernet switches (500\,ns or more). This latency advantage becomes even greater in large networks like a WAN with multiple hops. IB supports RDMA (Remote Direct Memory Access)~\cite{rdmaconsortiumHome} for efficient data transfer between nodes in a data center. 

Since the advent of IB, its development speed has been faster than that of Ethernet, due to its value proposition of accelerating interconnection between server nodes in high-performance computing centers. IB switches typically have significantly shorter forwarding delays and lower network latency than Ethernet due to their optimized and simplified Layer 2 processing.
For example, IB switches use only 16-bit LID to search for forwarding path information and apply cut-through technology to shorten the forwarding delay, which is significantly faster than Ethernet switches that typically use store-and-forward and MAC table lookup addressing as the Layer 2 network transmission model. IB applies end-to-end flow control for sending and receiving packets in the IB network, which can achieve a packet-loss-free network. IB switches and network cards have unique optimizations (e.g., SHARP, Adaptive Routing), which offer further performance advantages over Ethernet switches in AI training, especially for large-scale deployments. The AI industry has taken advantage of these unique performance benefits for training LLMs. For example, large-scale LLM training systems such as MT-NLG have relied on tightly coupled A100 GPU clusters and high-performance intra-cluster networking, illustrating why low-latency, high-bandwidth interconnects are central to frontier-scale training. 

Transitioning LLM training to a geo-distributed fabric introduces fundamental challenges related to the Wide Area Network (WAN) and ecosystem heterogeneity.

\subsection{The Geo-Distributed Training Challenges}

LLM training over a geo-distributed fabric faces new performance challenges that do not exist in the single cloud center environment.
\begin{itemize}
    \item \textbf{Latency and Bandwidth Constraints:} Physical distance imposes high latency on WAN links (tens to hundreds of milliseconds), orders of magnitude higher than intra-data center networks. WAN bandwidth is also scarce and expensive, and naive use can lead to catastrophic performance degradation \cite{gaia_nsdi17}.
    \item \textbf{Heterogeneity and Variability:} A geo-distributed fabric is inherently heterogeneous in terms of network performance, GPU types, rental prices, energy cost, turning resource allocation into a multi-objective optimization problem \cite{gaia_nsdi17}.
\end{itemize}

\subsection{Communication Hierarchy and Bottlenecks}

Performance is gated by the slowest link. In a pipeline this holds literally. The slowest wide-area hop sets the rate of the entire pipeline whenever the per-micro-batch transfer is comparable to or longer than a stage's compute (Section~\ref{sec:effects}). The network interconnects form a clear hierarchy:
\begin{itemize}
    \item \textbf{Tier 1: Intra-Node (NVLink):} Highest performance, connecting GPUs within a single server node with massive bandwidth and smallest latency \cite{NVIDIANVLinkNVSwitch}.
    \item \textbf{Tier 2: Inter-Node (InfiniBand):} High-speed fabric connecting GPU nodes within a data center, enabling efficient scaling and high throughput communication \cite{li2019evaluating}.
    \item \textbf{Tier 3: Inter-Datacenter (WAN):} High latency (10--200+\,ms RTT) and comparatively low bandwidth, representing the primary performance bottleneck~\cite{gaia_nsdi17}.
\end{itemize}

An ideal parallelization strategy should minimize the data volume traversing the slow WAN links and maximize the overlap between computation and communication, thereby mitigating the crippling effects of latency. The variance in latency between major cloud regions, which such a strategy must navigate, is substantial.
By intelligently partitioning the model and the data, topology-aware scheduling can address these constraints and is widely posited as the path toward making large-scale, geo-distributed training practical: a proposition our evaluation puts to the test.

\subsection{A Hybrid Parallelism Strategy}

\begin{figure}[t]
    \centering
    \includegraphics[width=\columnwidth]{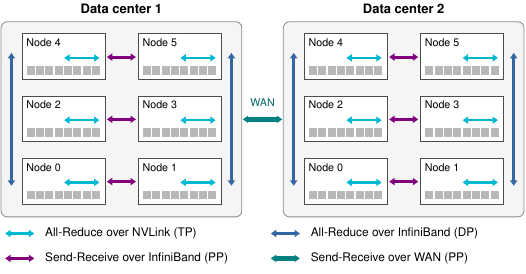}
    \caption{Communications for 3D (TP, DP, PP) hybrid parallelization, shown for $(8,3,4)$: 4-way tensor parallelism among the GPUs of a node (NVLink), 3-way data parallelism across the three nodes of a column (InfiniBand), and 4-way pipeline parallelism with two stages per data center, so stage boundaries cross InfiniBand inside a data center and the WAN between data centers. In the rest of this paper, $(tp,dp,pp)$ denotes $tp$-way tensor, $dp$-way data, and $pp$-way pipeline parallelism.}
    \label{fig:multicloud}
\end{figure}

\begin{table}[t]
\centering
\caption{Comparison of 3D parallelization strategies and ideal network fabrics.}
\label{tab:parallelism-comparison}
\tablebodyfont
\setlength{\tabcolsep}{3pt}
\begin{tabularx}{\columnwidth}{@{}l*{4}{>{\raggedright\arraybackslash}X}@{}}
\toprule
\textbf{Strategy} & \textbf{Granularity of split} & \textbf{Collective(s)} & \textbf{Frequency} & \textbf{Ideal network fabric} \\ \midrule
Data (DP) & Training data mini-batch & All-Reduce & Once per training step & Inter-node (InfiniBand) \\
Pipeline (PP) & Model layers (stages) & Point-to-point (Send/Receive) & Once per micro-batch & Inter-DC (WAN) \\
Tensor (TP) & Tensors within layers & AllGather, ReduceScatter & Multiple times per layer & Intra-node (NVLink) \\ \bottomrule
\end{tabularx}
\end{table}

Given these distinct characteristics, the most effective approach for training over geo-distributed GPUs is a \textbf{hybrid parallelism strategy} that is explicitly aware of the underlying network topology. This approach, used by CrossPipe~\cite{crosspipe2025} and related systems, maps parallelism strategies to network links based on their latency and bandwidth characteristics. The consensus architecture is as follows (see Table~\ref{tab:parallelism-comparison}):
\begin{itemize}
    \item \textbf{Pipeline Parallelism (PP) Across Data Centers:} The model is partitioned into stages, with each stage in a different data center. Communication between stages occurs over the WAN. This is viable because PP communicates once per micro-batch rather than per layer. Under 1F1B, however, each crossing sits on the dependency chain between adjacent stages. When the transfer is comparable to or longer than a stage's compute (\StageTime{}), it adds a delay $\tau$ per micro-batch to every iteration ($\tau =$ \tauUS{} across the United States and \tauGThree{} across continents with untuned TCP). When it is much shorter, as with tuned transport, most of it overlaps computation~\cite{harlap2018pipedream,yang2021edgepipeline} (Section~\ref{sec:effects}). 
    \item \textbf{Tensor (TP) and Data Parallelism (DP) Within Data Centers:} TP's intense communication demands are confined to GPUs within a server (NVLink). At the same time, DP's All-Reduce operations occur over the fast local network (InfiniBand). Running these over a WAN would be prohibitively slow as demonstrated in prior studies~\cite{bang2024vtrain,palak2024improvingtrainingtimegpu}. Consequently, each data center hosts all $dp$ replicas of its contiguous block of pipeline stages: with three data centers and $(8,12,35)$, each site runs 11 or 12 stages of every replica (1{,}056--1{,}152 GPUs on InfiniBand), and every replica's pipeline crosses each inter-site cut.
\end{itemize}

This hybrid approach aligns with emerging industry best practices for multi-data center LLM training.
It aligns the communication intensity of each parallelism dimension with the capabilities of the underlying network hardware. This creates a clear, three-tiered communication hierarchy, as illustrated in \figurename~\ref{fig:multicloud}.

\begin{figure}[t]
     \centering
     \includegraphics[width=\columnwidth]{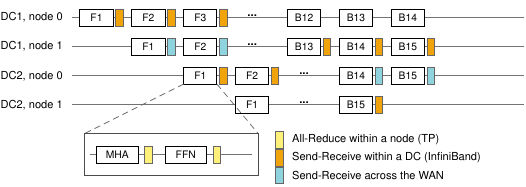}
     \caption{An example illustrating how 3D parallelism operates across two data centers, each with two GPU nodes applying pipeline parallelization. F$i$ and B$i$ denote the forward and backward passes of micro-batch~$i$; the inset expands one forward pass into its attention (MHA) and feed-forward (FFN) blocks, each followed by a tensor-parallel All-Reduce.}
     \label{fig:ppexample}
\end{figure}

To further illustrate the pipeline parallelization strategy across data centers and its impact on execution, \figurename~\ref{fig:ppexample} presents an example with a setting of two data centers, each with two GPU nodes. The example shows pipeline parallelization for inter-DC task scheduling in the forward and backward executions.

\subsection{Route Optimization}\label{sec:route-opt}
Our analysis of the communication hierarchy identifies inter-stage activation transfer under pipeline parallelism as the dominant contributor to the wide-area penalty (quantified in Section~\ref{sec:effects}), because pipeline stages exchange activations in the forward pass and activation gradients in the backward pass across the slow DC-to-DC links on every micro-batch. This points to a concrete mitigation: place pipeline stages so that adjacent stages, which communicate most heavily, sit on data centers connected by the lowest-latency, highest-bandwidth paths.

Because pipeline parallelism forms a chain, in which stage $i$ exchanges tensors only with stages $i{-}1$ and $i{+}1$, a placement is an ordering of the participating data centers along the pipeline, with each site hosting a contiguous block of stages. Since the slowest wide-area hop paces the pipeline in the regime that matters (Section~\ref{sec:effects}), the objective is to minimize the worst adjacent-site transfer time, not the sum. We find the bottleneck-optimal (\emph{minimax}) ordering exactly, by binary search over hop thresholds with a Hamiltonian-path check, which takes about a second for all sixteen regions. The hop's position along the pipeline also matters by a few percent, in a direction that depends on transport tuning, so we simulate both directions of the ordering and keep the faster. A nearest-neighbor greedy ordering matches the optimum for three sites and is within 5\,ms for seven, but for seventeen sites it leaves a 295\,ms hop where the optimum is 117\,ms. Section~\ref{sec:placement-results} evaluates these orderings.

\subsection{Inter-Data Center Communications}
Within a Google Cloud region, VMs reach 10--200\,Gbps of internal bandwidth depending on machine type. Traffic to another region over an external IP is capped at 25\,Gbps per VM for C3/C4 instances with Tier\_1 networking. We use this cap as the per-flow ceiling (Section~\ref{sec:netparams}). The cap is per VM: when the boundary nodes of all $dp$ replicas send to the same remote site, their flows share that site pair's capacity, which is $dp\times25$\,Gbps (300\,Gbps for $dp=12$) and, as a sensitivity, 50\,Gbps.

\section{Evaluation Environment}
\begin{figure}[t]
    \centering
    \includegraphics[width=\columnwidth]{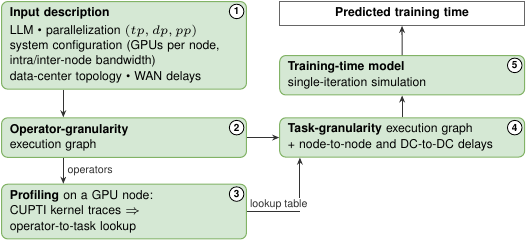}
    \caption{vTrainNet: key components of vTrainNet and simulation flow.}
    \label{fig:vtrainnet}
\end{figure}

\subsection{vTrainNet}\label{sec:vtrainnet}
vTrain~\cite{bang2024vtrain} is a framework for modeling cost-effective and computation-optimal training of LLMs. It provides the necessary tools to profile GPU cluster performance at fine granularity and predict the time required for LLM training across many thousands of GPUs within a single high-performance computing center. The framework has been validated against the reported training performance of Microsoft-NVIDIA's Megatron-Turing NLG within a single cluster~\cite{narayanan2021megatron}. 

In this work, we extend the vTrain~\cite{bang2024vtrain} environment to support 3D parallelism across DC-to-DC communication over the Ethernet communication model. \figurename~\ref{fig:vtrainnet} provides a high-level overview of the extended flow of vTrain simulation, named vTrainNet. vTrainNet takes input description files (step 1)  for simulator configuration, which contains the target LLM to evaluate, the number of data centers, topology of the DC-to-DC communication including network delays,  the total number of GPUs available for each cloud center, the training system configuration (e.g., number of GPUs within a node, intra-/inter-node communication bandwidth, DC-to-DC bandwidth and delays), and the LLM parallelization strategy (e.g., $(tp, dp, pp)$-way 3D parallelism). 

After parsing and validating the input files, vTrainNet then constructs a high-level operator-granularity execution graph which represents what computation and communication operators to execute, as defined by the LLM model architecture and the parallelization strategy employed (step 2 in \figurename~\ref{fig:vtrainnet}). 
Using the high-level operator-granularity execution graph, vTrainNet invokes its GPU cluster profiling module to determine which low-level CUDA kernels (tasks) to execute for each operator in the operator-granularity execution graph. The profiling module runs on a physical GPU node. It measures the actual time and latency incurred in executing the CUDA kernels and constructing an operator-to-task lookup table, as shown in \figurename~\ref{fig:vtrainnet} as step 3. 
Using the constructed lookup table, in step 4, vTrainNet translates the high-level operator-granularity execution graph into a low-level task-granularity execution graph that encapsulates the CUDA kernels used to execute the operator-granularity execution graph vertices. 
In the final step (step 5), vTrainNet simulates the single-iteration training time by referencing the task-granularity execution graph and the operator-to-task lookup table. 

The original vTrain models the training time of a single GPU cluster, where all the GPUs are situated in one data center, and IB provides inter-node communication within the same data center. The extended vTrainNet simulates cross-data center communication illustrated in \figurename~\ref{fig:multicloud}. 
In vTrainNet, inter-node Send-Receive and All-Reduce within the same cloud center use IB, while inter-node Send-Receives across data centers use TCP over Ethernet communication.

For a wide-area pipeline transfer over a link with round-trip time $\mathit{RTT}$, vTrainNet uses $t = \kappa A / \min(W/\mathit{RTT},\,C) + \rho\,\mathit{RTT}$, where $A = 80$\,MiB ($\approx$84\,MB) is one micro-batch's activation (forward) or activation gradient (backward), $1\times2048\times20480\times2$\,bytes,
$W$ the TCP window, $C$ the per-flow bandwidth and $\rho$ the share of the RTT charged as propagation. We report two ends of a range. \emph{Untuned}: $W=32$\,MB, $\kappa=2$ (vTrain's LAN convention) and $\rho=1$. \emph{Tuned}: $W=512$\,MB, $\kappa=1$ and $\rho=\tfrac12$. In both, a wide-area hop is never faster than the in-datacenter hop for the same send. $C$ is the 25\,Gbps per-VM cap, so the $dp=12$ replica flows of a site pair get 300\,Gbps in total. We also report the tuned end with 50\,Gbps shared per site pair. The model assumes persistent connections and no slow-start restart after idle~\cite{rfc5681}. Restarts would lengthen transfers. 

vTrainNet models pipeline parallelism with the 1F1B schedule used by Megatron-style training. Each stage fills the pipeline and then alternates one forward and one backward micro-batch. All results in this paper use 1F1B.

As in vTrain, accuracy comes from profiling. The profiling module executes each computation operator (e.g., the forward pass of a block) of the operator-granularity graph on the target GPU node and records its CUDA kernel traces with Nvidia's CUDA profiling interface (CUPTI)~\cite{NvidiaCuptiHome}. We collected these traces once, on A100 nodes, for the MT-NLG layer shapes (micro-batch 1 and 4, $tp{=}8$). Every simulation in this paper replays them, so the results can be reproduced without a GPU.

For modeling inter-node communications over multi-nodes such as All-Reduce communication latency, vTrain employs a latency-bandwidth model suggested by Nvidia’s NCCL~\cite{nvidiaNVIDIACollective}. Inter-region RTTs for the DC-to-DC TCP links come from Google's PerfKit inter-region measurements~\cite{googleperfkit}.

\subsection{Details of the Evaluation Environment}

Kernel traces were collected on A100 nodes with PyTorch 2.7.1~\cite{pytorchPyTorch} and CUPTI from CUDA 12.6, integrated into PyTorch as a C++ extension. Simulations replay those traces and need neither a GPU nor PyTorch. We ran them with Python 3.10 and 3.13 on Linux and obtained bit-identical results on two machines.
 The LLM training model is based on the code base of Microsoft’s Megatron-DeepSpeed~\cite{msrdeepseed}, which fully supports 3D parallelization for training transformer-based LLMs. 

We used the 530B Megatron-Turing NLG (MT-NLG)~\cite{smith2022usingdeepspeedmegatrontrain} model architecture and its parallelization strategy for evaluation. MT-NLG is the large language model that the original vTrain has validated against~\cite{bang2024vtrain}. The model contains details of its training system configuration.  We employed the same 3D parallelism and LLM training setting in the original vTrain paper~\cite{bang2024vtrain} \footnote{Although the evaluation could have applied the newer Nvidia GPU models, the decision was made to keep the same configuration as MT-NLG and the original vTrain paper for comparison purposes.}.

\textbf{Model.} A decoder-only LLM with a hidden size of 20,480, 105 decoder layers, and 128 attention heads.

\textbf{Compute budget.} MT-NLG reports three data points with $(8,d,35)$-way 3D parallelism, $d \in \{8,10,12\}$, i.e., $280d$ GPUs.

\textbf{Training dataset.} A total of 270 billion training tokens, where each training iteration consumes a batch of $1{,}920 \times 2{,}048$ tokens across all the GPUs in all the modeled cloud centers, equivalent to a total of around 68,000 training iterations for end-to-end training. 

\textbf{Data centers.} Varying number of data centers between 2 and 17 to support pipeline parallelism. Each data center hosts all $dp$ replicas of a contiguous block of pipeline stages, one node per stage per replica: for $(8,12,35)$ that is 132--144 nodes per site with three sites and 24--36 nodes per site with seventeen. We use the setting of a single data center as the baseline.  The data centers can be located in the same region, situated across the United States, or spread globally. 

In addition to (8 × d × 35), we experimented with two more settings of tensor/data/pipeline parallelism, (8, 12, 21) and (8, 24, 15). We picked these two extra settings because they are reported in the original vTrain paper as more cost-effective training plans over (8 × d × 35), where the cost saving could be more than \$0.6 million. 
 
We model GPU node instances with 8 NVIDIA A100 GPUs and 96 vCPUs. All results are simulations. No multi-data-center training run was executed. The IB configuration for intra-data center communication is based on the default vTrain setup. 

\subsection{Network Parameter Selection}\label{sec:netparams}
To configure the simulation environment, we use multi-region Google Cloud network performance as the baseline. PerfKit provides the inter-region RTTs we use. Google caps per-VM external egress at 25\,Gbps, which we use as the per-flow bandwidth ceiling.

To maximize TCP bandwidth for DC-to-DC communications, it is recommended to enlarge the TCP window size with ``sysctl tunables''.  The window scale extensions set by RFC 7323 expand the definition of the TCP window to use 30 bits, and then use an implicit scale factor to carry this 30-bit value in the 16-bit window field of the TCP header. All the Google cloud Linux virtual machines have this feature enabled by default. We report results at a 32\,MB window (untuned) and a 512\,MB window (tuned). \figurename~\ref{fig:window} shows the full sweep from 32 to 512\,MB.

\section{Result Analysis and Discussion}

\subsection{Effects of Distributed Training}\label{sec:effects}

\begin{figure}
\centering
    \includegraphics[width=\columnwidth]{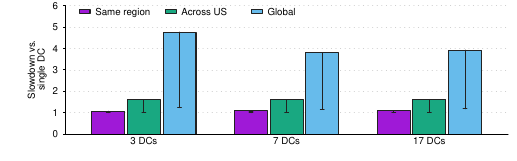}
\caption{Slowdown of $(8,12,35)$ over the single-DC baseline with stages split evenly across 3, 7 and 17 data centers (Table~\ref{tab:geo}; global sets in minimax order). Bars: untuned TCP; whiskers down to tuned transport.}
\label{fig:multidc}
\end{figure}

We experimented with three multi-cloud center settings, 3, 7, and 17 under the 3D parallelization configuration (8, 12, 35), one of the original configurations for MT-NLG. A single data center environment was used as the baseline. For each multi-cloud setting, we further explored three scenarios: all the cloud centers situated in the same region with proximity (e.g., all in the West Coast of the United States), across the United States (spanning from the West Coast to the East Coast), or located around the world (Europe, Asia, Australia, the Middle East, and the Americas). The locations for each scenario are listed in Table~\ref{tab:geo}. 

\begin{table}
\centering
\caption{Cloud center regions. Worst hop: the largest RTT between adjacent pipeline sites in the order simulated. Orders are the faster direction with untuned TCP; with tuned transport the reverse order is faster for the global sets (same hops). Seven- and seventeen-site same-region and U.S.\ settings use hand-built maps (same region: 7 and 6--8\,ms links; U.S.: 7--32\,ms links).}
\label{tab:geo}
\tablebodyfont
\setlength{\tabcolsep}{3pt}
\begin{tabularx}{\columnwidth}{@{}>{\raggedright\arraybackslash}p{0.17\columnwidth}>{\raggedright\arraybackslash}X r@{}}
\toprule
Setting & Regions (pipeline order) & Worst hop (ms) \\
\midrule
3 DCs (same region) & three sites 7\,ms apart & 7 \\
3 DCs (U.S.) & us-west1, us-central1, us-east1 & 32 \\
3 DCs (global) & asia-east1, us-west1, europe-north1 & 157 \\
7 DCs (global) & europe-north1, europe-west1, northamerica-northeast1, us-east1, us-west1, asia-east1, asia-south1 & 118 \\
17 DCs (global) & all 16 PerfKit regions~\cite{googleperfkit}, us-west1 hosting two sites, minimax order & 117 \\
\bottomrule
\end{tabularx}
\end{table}

\begin{figure}[!t]
\centering
    \includegraphics[width=\columnwidth]{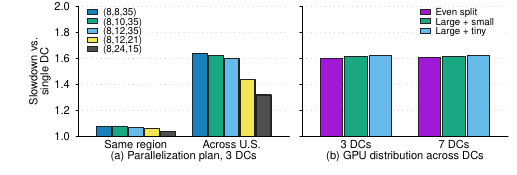}
\caption{Slowdown over the single-DC baseline, untuned TCP. (a) Parallelization plans, three data centers in the same region or across the United States; tuned transport: 1.00--1.01$\times$ for every plan. (b) Non-uniform distribution of GPU nodes across U.S.\ sites, $(8,12,35)$: an even split, or one large data center with small or tiny ones. One large site hosts 71\% (with small) or 89\% (with tiny) of the stages for three sites, and 49\% or 66\% for seven.}
\label{fig:config}
\end{figure}

Every geo-distributed setting is at least as slow as the single-DC baseline (\figurename~\ref{fig:multidc}), and the penalty follows distance. For three sites it is \SlowSameRange{} within a region, \SlowUSRange{} across the United States, and \SlowGThreeRange{} on three continents, from tuned transport to untuned TCP. With untuned TCP the number of sites matters far less than their order, because the slowest hop paces the pipeline. Across the United States the worst hop is 32\,ms whether three, seven or seventeen sites participate, and all three slow by about \SlowUS{}. Across continents each micro-batch adds 0.72--0.97\,s of wide-area delay, more than a stage's compute (\StageTime{}). Two sites joined by one 157\,ms hop run \SlowTwoGlobal{} slower, within 2\% of three sites whose worst hop is 157\,ms. Seventeen sites in minimax order (worst hop 117\,ms) run \SlowGSeventeenPlaced{} slower. The same sites in alphabetical order, with a 293\,ms Australia--Europe hop, run \SlowGSeventeenNaive{} slower. With tuned transport the transfer shrinks below a stage's compute, most of it overlaps computation, and the minimax-ordered global sets slow by only \SlowGSevenOpt{} to \SlowGThreeOpt{}, unless the sites share little bandwidth. At 50\,Gbps per site pair, three global sites slow by \SlowGThreeOptFifty{}.

\figurename~\ref{fig:config}(a) varies the parallelization plan. With untuned TCP, across all five plans the added time is the number of micro-batches each pipeline replica processes, $m = 1920/dp$, times a near-constant per-micro-batch delay $\tau$ set by the worst hop ($\tau \approx$ \tauUS{} across the United States, within 2\% over all plans). Raising $dp$ shortens each replica's queue of micro-batches, and fewer pipeline stages make each stage heavier, so (8,12,21) and (8,24,15) slow down least. In dollar terms the effect of $dp$ cancels: the wait idles $m\,\tau$ seconds on all $tp\cdot dp\cdot pp$ GPUs, i.e.\ $1920\,\tau\,tp\cdot pp$ GPU-seconds per iteration, so the extra GPU cost depends only on GPUs per pipeline replica (about \$28k per unit of $tp\cdot pp$, Table~\ref{tab:totalcost}). With tuned transport the transfer mostly overlaps compute and every plan slows by only 0.4--1.4\%.  
\figurename~\ref{fig:config}(b) distributes GPUs unevenly across the U.S.\ sites. The slowdown is essentially unchanged (1.61--1.62$\times$, versus 1.60--1.61$\times$ for an even split) for both three and seven sites. How many GPUs each site hosts matters little, because the pipeline still crosses the same worst hop once per micro-batch.

\begin{figure}[!t]
\centering
    \includegraphics[width=\columnwidth]{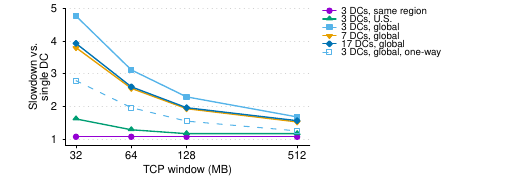}
\caption{Slowdown of $(8,12,35)$ vs.\ TCP window (log scale) for 3, 7 and 17 data centers, payload $2A$ and full RTT; dashed: three global sites with one-way payload $A$ and delay RTT/2. Each curve keeps one chain direction. Where the reverse was also simulated (solid curves at 32\,MB, dashed curve at 512\,MB. Table~\ref{tab:placement}), it is at most 0.9\% and 1.8\% faster, respectively. The other points were simulated in one direction only.}
\label{fig:window}
\end{figure}

\textbf{How much is communication, and how sensitive is it?} Compute and intra-site communication are identical with and without wide-area links, so the wide-area share of each iteration is $(T_{\text{multi}}-T_{\text{single}})/T_{\text{multi}}$: \WANshareSame{} within a region, \WANshareUS{} across the United States and \WANshareGlobal{} for three sites across continents with untuned TCP, and 0\%, 1\% and 19\% with tuned transport. The untuned share is window-limited. A 32\,MB window is far below the $\sim$490\,MB bandwidth-delay product of a 25\,Gbps, 157\,ms path, so the window, not the 25\,Gbps cap, sets throughput. \figurename~\ref{fig:window} shows the slowdown as the window grows from 32 to 512\,MB. Three global sites improve from \SlowGThree{} to \SlowGThreeTuned{} with the window alone, and to \SlowGThreeOneWayTuned{} with one-way payload and delay in the same ordering (\SlowGThreeOpt{} with the chain reversed). Same-region training is unaffected. 

\subsection{Training Cost Analysis}\label{sec:cost}

Training giant LLMs incurs a significant cost. The high budget for training foundation models is one of the often-cited reasons for decentralization and democratized training. In this subsection, we examine the cost analysis across multiple data centers. As described earlier, one of the main reasons for including the configurations of (8, 12, 21) and (8, 24, 15) is that these two configurations are the most cost-effective according to the exhaustive design space exploration in the original vTrain paper. 

As demonstrated by the results in Table~\ref{tab:totalcost}, under all configurations, multi-data center training incurs a significant extra cost in dollars. The extra GPU-time cost is \$3.3--7.9M for three U.S.\ sites with untuned TCP and, as derived in Section~\ref{sec:effects}, depends only on GPUs per pipeline replica: the three $(8,x,35)$ plans all add \$7.85--7.88M. 
Egress adds a further \$3.67M at multi-provider prices for every plan (Table~\ref{tab:totalcost}).
With tuned transport the GPU extra falls to \$0.04--0.17M per plan, and egress dominates the extra cost. Aligned with the findings in vTrain, the configurations of (8, 12, 21) and (8, 24, 15) are more cost-effective than (8, x, 35), with a smaller increase in the total budget. This implies that these two configurations offer cost advantages in both single and multi data-center settings. 

\begin{table}
\centering
\tablebodyfont
\caption{Egress cost of one MT-NLG training run vs.\ number of data centers, all data-parallel replicas. Costs are the same for every $(tp,dp,pp)$ plan and at both ends of the transport range. Percentages are of the $(8,12,35)$ single-site GPU budget (\$13.0M at \$5/GPU-hour). Prices are per GiB ($2^{30}$ bytes}
\label{tab:bwcost}
\begin{tabular}{@{}rrrrrr@{}}
\toprule
 & & \multicolumn{2}{c}{\$0.02/GB} & \multicolumn{2}{c}{\$0.09/GB} \\
\cmidrule(lr){3-4}\cmidrule(lr){5-6}
Sites & Cuts & Cost & \% of budget & Cost & \% of budget \\
\midrule
2 & 1 & \$0.4M & 3\% & \$1.8M & 14\% \\
3 & 2 & \$0.8M & 6\% & \$3.7M & 28\% \\
7 & 6 & \$2.4M & 19\% & \$11.0M & 85\% \\
17 & 16 & \$6.5M & 50\% & \$29.4M & 226\% \\
\bottomrule
\end{tabular}
\end{table}

When sites belong to different providers, every byte crossing a pipeline cut is billed as egress~\cite{egressCosts,microsoftPricingBandwidth}: for example \$0.09/GB on AWS, while Google Cloud charges about \$0.02/GB between its own North American regions. Each data-parallel replica's pipeline crosses every cut, so per iteration each cut carries the forward activations and backward gradients of all $1920$ micro-batches:
\[
  \text{egress} = (\#\text{cuts}) \times 2 \times \frac{\text{global batch}}{\text{micro-batch}} \times A \times \text{iterations},
\]
independent of $tp$, $dp$, and $pp$. 
Volumes are binary ($A$ = 80\,MiB, i.e., 600\,GiB per iteration for three sites) and priced per GiB.
For MT-NLG this is \EgressPerCut{} per cut at \$0.09/GB: \EgressThreeDC{} (\EgressThreePct{} of the single-site budget) for three sites and \EgressSeventeenDC{} (\EgressSeventeenPct{}) for seventeen (Table~\ref{tab:bwcost}). Egress is thus not a footnote to the GPU bill. It is a second, transport-independent cost of going wide. Because egress does not shrink with transport tuning, it sets a floor on the break-even discount. The discount must at least cover egress as a share of the GPU budget.

\begin{table*}
\centering
\caption{Multi-data center MT-NLG training plan cost vs.\ the single-data-center baseline, for three data centers spread across the United States (the realistic decentralized scenario of \figurename~\ref{fig:multidc}). Iteration time is the multi-data-center value. GPU cost assumes \$5/GPU-hour and the full $\sim$68k-iteration run. Untuned TCP; egress at \$0.09/GB for all replicas; totals are computed before rounding; last column: slowdown with tuned transport.}
\label{tab:totalcost}
\tablebodyfont
\begin{tabular}{@{}lrrrrrrrr@{}}
\toprule
(tp,dp,pp) & Iteration (s) & Days & \# GPUs & GPU cost & Extra GPU cost & Egress & Total extra & Tuned slowdown \\
\midrule
(8,8,35)  & 95.5 & 75.2 & 2,240 & \$20.21M & \$7.88M & \$3.67M & \$11.55M & 1.01$\times$ \\
(8,10,35) & 77.7 & 61.1 & 2,800 & \$20.54M & \$7.87M & \$3.67M & \$11.54M & 1.01$\times$ \\
(8,12,35) & 65.8 & 51.8 & 3,360 & \$20.87M & \$7.85M & \$3.67M & \$11.53M & 1.01$\times$ \\
(8,12,21) & 79.9 & 62.9 & 2,016 & \$15.22M & \$4.64M & \$3.67M & \$8.31M & 1.01$\times$ \\
(8,24,15) & 50.3 & 39.6 & 2,880 & \$13.67M & \$3.31M & \$3.67M & \$6.99M & 1.00$\times$ \\
\bottomrule
\end{tabular}
\end{table*}

\begin{figure}[t]
    \centering
    \includegraphics[width=\columnwidth]{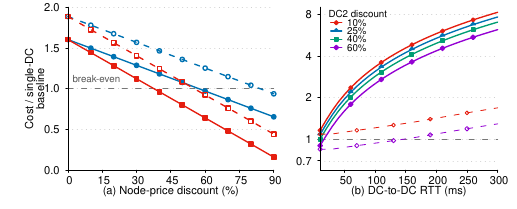}
    \caption{Relative cost of $(8,12,35)$ vs.\ the single-DC baseline, untuned TCP. (a) Three U.S.\ sites vs.\ node-price discount. Circles: discount on DC2--DC3 only (mixed fleet); squares: discount on all sites; dashed, open markers: with \$0.09/GB egress. Break-even: \BEUSAllEg{} (all discounted) and \BEUSMixedEg{} (mixed) with egress; \BEUSAllEgRange{} and \BEUSMixedEgRange{} across the transport range. (b) Two sites vs.\ RTT (10--300\,ms; log-scale cost axis) and discount on DC2 (10--60\%), with \$0.09/GB egress; dashed, open markers: tuned transport (10\% and 60\%). A nearby, modestly discounted provider beats a distant, deeply discounted one. At 10\,ms a 40\% discount is within 1\% of the baseline and 60\% is below it, while at 40\,ms even 60\% leaves cost 43\% above it.}   
    \label{fig:price}
\end{figure}

Sites rented from different providers need not share a price. We hold the single-site baseline at \$5/GPU-hour and consider two fleet compositions: a \emph{mixed} fleet, in which an anchor site (DC1) pays the baseline price and the other sites are discounted, as when an owned cluster is extended with rented capacity; and a \emph{fully discounted} fleet sourced entirely from the market. Listing prices such as those in Section~\ref{sec-problem-statement}~\cite{silicondata} are not directly comparable to the baseline. They price individual GPUs without service-level or fabric guarantees, whereas each site here must host an InfiniBand-connected block of about 1,100 GPUs. We therefore report break-even as a discount relative to the centralized option for the same job (\figurename~\ref{fig:price}(a)).

To further evaluate the price factor, we narrow it to two data centers, DC1 and DC2, where DC1 is used as the baseline. This represents a common decision scenario in which one data center with limited capability is selected first because of its low GPU node price. The LLM trainer then needs to select another provider among the alternatives to meet the total GPU number demanded by the training task. We assume that the trainer has a list of DC options, each with a GPU node price quote and the necessary data, such as the location of the data center and its network delay relative to DC1. With such information available, the trainer can make an informed decision regarding the total training cost. \figurename~\ref{fig:price}(b) plots normalized total training cost with varying RTT and GPU node-price discount (relative to DC1's price). For instance, the trainer may choose between a nearby provider at a smaller discount and a distant one offering a larger discount. As the figure shows, proximity often wins. A low-RTT provider at a modest discount can yield lower total cost than a deeply discounted but high-RTT one, because the time penalty from the wide-area link outweighs the node-price saving. The near-linear dependence on RTT follows from the window-limited transfer time. Tuned transport flattens the curve (dashed lines in \figurename~\ref{fig:price}(b)).

With all sites discounted, break-even is $x^* = 1-(1-e)/S$, where $S$ is the slowdown and $e$ the egress cost as a share of the baseline GPU budget, so $x^* \ge e$ however fast the transfers are. Table~\ref{tab:breakeven} reports $x^*$ for both fleet compositions at both ends of the transport range. Within a region the slowdown is small and egress dominates. With untuned TCP, multi-provider egress alone raises the mixed fleet's break-even from \BESameMixed{} to \BESameMixedEg{}. With \$0.09/GB egress, a fully discounted fleet breaks even at \BEUSAllEgRange{} across the United States and at \BEGThreeAllEgRange{} for three globally dispersed sites (tuned transport to untuned TCP). A mixed fleet of the latter never breaks even with untuned TCP, because the anchor site's GPU-hours alone exceed the baseline, and needs 63\% with tuned transport. Seven multi-provider sites need \BEGSevenAllEgRange{}, and seventeen never break even at either end, since their egress alone exceeds the baseline.

\begin{table}[!t]
\centering
\caption{Break-even node-price discount for $(8,12,35)$, tuned transport -- untuned TCP. All: every site discounted; mixed: DC1 at full price. ``never'': no discount up to 100\% reaches the single-DC cost.}
\label{tab:breakeven}
\tablebodyfont
\begin{tabular}{@{}lrrrr@{}}
\toprule
 & \multicolumn{2}{c}{All discounted} & \multicolumn{2}{c}{Mixed} \\
\cmidrule(lr){2-3}\cmidrule(lr){4-5}
Setting & no egress & \$0.09/GB & no egress & \$0.09/GB \\
\midrule
Same region, 3 & \BESameAllNoEgRange & \BESameAllEgRange & \BESameMixedNoEgRange & \BESameMixedEgRange \\
U.S., 3 & \BEUSAllNoEgRange & \BEUSAllEgRange & \BEUSMixedNoEgRange & \BEUSMixedEgRange \\
Global, 3 & \BEGThreeAllNoEgRange & \BEGThreeAllEgRange & \BEGThreeMixedNoEgRange & \BEGThreeMixedEgRange \\
Global, 7 & \BEGSevenAllNoEgRange & \BEGSevenAllEgRange & \BEGSevenMixedNoEgRange & \BEGSevenMixedEgRange \\
Global, 17 & \BEGSeventeenAllNoEgRange & \BEGSeventeenAllEgRange & \BEGSeventeenMixedNoEgRange & \BEGSeventeenMixedEgRange \\
\bottomrule
\end{tabular}
\end{table}

\subsection{Topology-Aware Pipeline Placement}
\label{sec:placement-results}
This section evaluates the topology-aware placement orderings sketched in Section~\ref{sec:route-opt}. Because pipeline parallelism forms a chain, a placement is an ordering of the chosen data centers along the pipeline. We compare the bottleneck-optimal \emph{minimax} ordering (faster of its two directions), the nearest-neighbor \emph{greedy} ordering, \emph{random} orderings (all six for three sites, ten for seven and seventeen), 
two fixed reference orderings (hand-built and alphabetical), and a pessimistic \emph{worst} reference that always moves to the farthest remaining site, all for $(8,12,35)$ at both ends of the transport range. Table~\ref{tab:placement} reports the slowdown over the single-data-center baseline.

\begin{table}[ht]
\centering
\tablebodyfont
\caption{Pipeline placement for $(8,12,35)$: slowdown vs.\ the single-DC baseline with untuned TCP and tuned transport. Minimax: bottleneck-optimal order, faster of its two directions; random ($n$): mean over $n$ orderings; worst: always move to the farthest remaining site (a pessimistic reference, not necessarily the slowest ordering); hand-built, alphabetical: fixed reference orderings. --: no single worst hop (mean over orderings).}
\label{tab:placement}
\setlength{\tabcolsep}{4pt}
\begin{tabular}{@{}llrrr@{}}
\toprule
Region set & Placement & Worst hop (ms) & Untuned & Tuned \\
\midrule
3 DCs (U.S.)         & greedy & 32 & 1.62$\times$ & 1.01$\times$ \\
                 & minimax & 32 & 1.60$\times$ & 1.01$\times$ \\
                 & random (6) & -- & 2.16$\times$ & 1.05$\times$ \\
                 & worst & 64 & 2.46$\times$ & 1.06$\times$ \\
\midrule
3 DC (global)    & greedy & 157 & 4.77$\times$ & 1.25$\times$ \\
                 & minimax & 157 & 4.77$\times$ & 1.23$\times$ \\
                 & random (6) & -- & 6.42$\times$ & 1.40$\times$ \\
                 & worst & 247 & 7.36$\times$ & 1.47$\times$ \\
                 & hand-built & 157 & 4.77$\times$ & 1.25$\times$ \\
\midrule
7 DC (global)    & greedy & 123 & 3.96$\times$ & 1.19$\times$ \\
                 & minimax & 118 & 3.80$\times$ & 1.15$\times$ \\
                 & random (10) & -- & 6.65$\times$ & 1.42$\times$ \\
                 & worst & 247 & 7.57$\times$ & 1.47$\times$ \\
                 & hand-built & 185 & 5.75$\times$ & 1.30$\times$ \\
\midrule
17 DC (global)   & greedy & 295 & 8.03$\times$ & 1.63$\times$ \\
                 & minimax & 117 & 3.93$\times$ & 1.18$\times$ \\
                 & random (10) & -- & 8.10$\times$ & 1.59$\times$ \\
                 & worst & 317 & 9.61$\times$ & 1.70$\times$ \\
                 & alphabetical & 293 & 8.75$\times$ & 1.61$\times$ \\
\bottomrule
\end{tabular}
\end{table}

Three findings stand out. First, ordering matters, and more so with more sites. The minimax ordering is \PlacementGainUS{} faster than the mean random ordering for three U.S.\ sites, \PlacementGainMax{} for seven global sites and \PlacementGainSeventeen{} for seventeen with untuned TCP, and 1.04--1.34$\times$ with tuned transport (computed before rounding). The \emph{worst hop} column explains why. The seven-site minimax order routes through intermediate sites and lowers the worst hop to 118\,ms from the 157\,ms of the three-site set, which is why seven well-placed global sites outrun three. Second, greedy ordering is not enough at scale. For seventeen sites it leaves a 295\,ms hop and runs 8.03$\times$ slower, more than twice the minimax order. Third, placement cannot remove the slowest unavoidable hop. The best ordering of all seventeen sites still has a 117\,ms hop and runs \SlowGSeventeenPlaced{} slower than one site. Placement is a real but bounded mitigation, smaller than transport tuning (\figurename~\ref{fig:window}).

\subsection{From Geo-Distributed DCs to Permissionless P2P: A Reliability Sensitivity}
\label{sec:p2p-overlay}
Our simulated results model the \emph{optimistic} case: reliable, enterprise-grade data centers. Permissionless peer-to-peer (P2P) GPU markets add two penalties the single-iteration model does not capture, both of which compound over the long ($\sim$68k-iteration) runs that frontier training requires. We quantify them with an analytic overlay applied \emph{on top of} the simulated per-iteration time. It introduces explicit, tunable assumptions and is therefore reported as a sensitivity analysis rather than a validated prediction.

\textbf{Straggler tax.} In 1F1B every iteration advances in lockstep, so it lasts as long as its slowest stage. We model each stage's speed in a given iteration by a factor $s_i$, independent and identically distributed (i.i.d.) across the $pp$ stages and drawn from a lognormal with median~1 and log-space spread~$\sigma$ (larger $\sigma$ means a more heterogeneous fleet), and scale the whole simulated iteration by $\max_i s_i$, a pessimistic simplification that also stretches the wide-area wait. The straggler tax is the mean $\mathbb{E}[\max_i s_i]$. The maximum of many draws far exceeds a typical one. For $pp{=}35$ the tax is $1.5\times$ at $\sigma{=}0.2$ and $2.4\times$ at $\sigma{=}0.4$. Checkpointing cannot remove it.

\textbf{Failure-restart amplification.} With per-node mean-time-between-failures (MTBF) and a fleet of $\sim$420 nodes, failures arrive as a Poisson process. Each failure forfeits the work since the last checkpoint (on average half a checkpoint interval). The resulting wall-clock multiplier is $1+\lambda_{\mathrm{fleet}}\,T_c/2$ for checkpoint interval $T_c$. Unlike the straggler tax, this penalty is \emph{mitigable}. Frequent checkpointing shrinks it toward~1. With a checkpoint every 200 iterations it is $1.05\times$ for one data center at MTBF~10{,}000\,h, but the interval lasts longer on slower runs: $1.23\times$ for three global sites with untuned TCP and $1.06\times$ with tuned transport. Stragglers also lengthen each iteration and therefore each checkpoint interval, so in the pessimistic corner ($\sigma{=}0.4$, MTBF~2{,}000\,h) the failure multiplier reaches \FailPess{} with untuned TCP and \FailPessOpt{} with tuned transport. Checkpointing at a fixed wall-clock interval instead caps it at \FailPessWallClock{} (\PtwoPCornerWallClock{} combined with the straggler tax, untuned).

Combined, the pessimistic P2P corner (globally dispersed, heterogeneous and failure-prone) reaches \PtwoPCorner{} on top of the \SlowGThree{} wide-area slowdown with untuned TCP, about 42$\times$ slower than one data center, and \PtwoPCornerOpt{} with tuned transport, about 5$\times$ slower than one data center. The straggler tax is the fundamental P2P penalty, since heterogeneity is unavoidable in open markets. Failure overhead is controllable with disciplined, wall-clock checkpointing. Permissionless settings are therefore unlikely to fare better than the geo-distributed case.

\section{Optimization Opportunities}\label{sec:opt-opportunities}

Our characterization shows geo-distributed training is costly at both ends of the transport range, and it also pinpoints \emph{where} effort would move the needle most.

\textbf{Wide-area transport (highest leverage).} Larger windows or parallel flows cut the three-site global slowdown from \SlowGThree{} to \SlowGThreeTuned{} in our model with the window alone (\TransportGain{}), and to \SlowGThreeOpt{} with one-way payload and delay. Multi-flow transports such as MPTCP~\cite{180723} and ATLAS~\cite{palak2024improvingtrainingtimegpu} pursue this. Its value depends on the bandwidth sites actually share. At 50\,Gbps per site pair the tuned slowdown is \SlowGThreeOptFifty{}. SD-WAN flow prioritization across sites is a complementary direction.

\textbf{Bottleneck-aware placement and scheduling.} Placement recovers up to \PlacementGainSeventeen{} over random orderings with untuned TCP and should minimize the worst hop, not the total RTT (Section~\ref{sec:placement-results}). Global schedulers in the spirit of MAST~\cite{choudhury2024mast} and lightweight asynchronous checkpointing complement it. Fewer pipeline cuts reduce egress linearly, and egress, unlike time, does not shrink with transport tuning. Choosing sites to minimize cuts is the economic lever at the tuned end.

\textbf{RDMA over WANs.} WAN-grade RDMA (RoCE v2, iWARP) with congestion control tailored to LLM traffic can lower per-byte overhead~\cite{10355634,10.1145/3098583.3098588}, though inter-DC RDMA raises congestion-control, buffering and load-balancing challenges~\cite{fi17060242}. MP-RDMA adds path diversity~\cite{8895760}.

\section{Related Work}

\textbf{Geo-Distributed AI Training.} Geo-distributed training exploits data locality and avoids single-site limits. Early work showed near-LAN performance with careful design~\cite{gaia_nsdi17}. Recent systems target WAN-scale LLMs, e.g., ATLAS with multi-path transport and pipeline scheduling~\cite{palak2024improvingtrainingtimegpu} and MAST for global workload placement~\cite{choudhury2024mast}. In parallel, decentralized training aggregates heterogeneous, unreliable providers~\cite{dong2025beyond}. Petals~\cite{borzunov-etal-2023-petals} and Yuan et al.~\cite{yuan2022decentralized} enable Internet-scale fine-tuning/training using communication- and heterogeneity-aware techniques~\cite{tang2024fusionllm,lim2024accelerating,jiang2024megascale,shen2024efficient,yang2024holmes,yuan2022decentralized}. We model enterprise geo-distributed sites directly and extend the analysis to permissionless settings through a sensitivity overlay.

\textbf{Low-communication training.} Local SGD~\cite{stich2019local} and DiLoCo~\cite{douillard2023diloco} reduce how often the wide-area link is used, trading synchronization frequency for optimization behavior; SWARM~\cite{ryabinin2023swarm} tolerates slow and unreliable peers with randomized pipelines; and INTELLECT-1 applied DiLoCo to decentralized pretraining~\cite{jaghouar2024intellect1}. Our results quantify the synchronous cost these methods avoid.

\textbf{Hybrid Parallelization Strategies.} LLM training combines data, pipeline~\cite{huang2019gpipe}, and tensor parallelism~\cite{narayanan2021megatron}. Megatron-LM~\cite{narayanan2021megatron} pioneered their composition. Later work automates topology-aware hybrids, e.g., Alpa~\cite{zheng2022alpa} and Varuna’s pipelined data-parallel design for multi–data center links~\cite{athlur2021varuna}. We extend this direction with a simulation framework to assess how network conditions affect end-to-end time and cost.

\textbf{Communication Optimization.} Because communication is the primary bottleneck in distributed training, a large body of work optimizes it directly: compressing transferred gradients and activations, e.g., 3D-parallelism aware compression~\cite{song2023optimuscc}, and designing bandwidth-optimal collectives such as ring all-reduce~\cite{patarasuk2009bandwidth}.
vTrainNet evaluates how network conditions and communication patterns shape end-to-end time and cost, informing where such optimizations help most.

\textbf{Modeling of LLM Training Performance.} Recent tools model LLM training at scales from single nodes to thousands~\cite{kundu2024performance,bang2024vtrain}, using analytical~\cite{10.1145/3581784.3607102,10158196} or profile-based methods. vTrain is profile-based, capturing fine-grained GPU execution from profiled kernel traces, outperforming other profile-based tools for transformers~\cite{10289240}. Our extension scales it across geo-distributed data centers.

\section{Conclusion}

Geo-distributed LLM training has been advocated as an alternative to a single data center, but its performance and cost had not been systematically evaluated. Using vTrainNet with MT-NLG~530B, we find that synchronous training across distant sites pays twice. Every pipeline cut adds egress that no transport tuning removes.
Training slows by \SlowUS{} across the United States and \SlowGThree{} across continents, and break-even needs \BEUSAllEg{} and \BEGlobalAll{} discounts. Tuned transport with ample inter-site bandwidth shrinks the slowdown to \SlowUSOpt{} and \SlowGThreeOpt{}, yet three global multi-provider sites still need a \BEGlobalAllOptimistic{} discount.
Permissionless settings add a straggler tax that checkpointing cannot remove.

\bibliographystyle{IEEEtran}
\bibliography{ipdps27/ref}
\end{document}